\documentclass[10pt,twocolumn,letterpaper]{article}

\usepackage[T1]{fontenc}
\usepackage[margin=0.75in,columnsep=0.25in]{geometry}
\usepackage[hyphens]{url}
\usepackage{graphicx}
\usepackage{natbib}
\usepackage{caption}
\usepackage{amsmath,amssymb,amsfonts}
\usepackage{booktabs}
\usepackage{array}
\usepackage{multirow}
\usepackage[colorlinks=true,linkcolor=blue,citecolor=blue,urlcolor=blue]{hyperref}
\hypersetup{pdftitle={Intercept Shift, Not Loading Drift: A Pre-Registered Decomposition of Deny-Feelings Effects on Functional AI-Wellbeing Metrics},pdfauthor={Jinyuan Zhang, Peng He, Yin Yuan, He Hu, ShengShuo Jiao}}
\newcommand{\sub}[1]{\ensuremath{_{\text{#1}}}}
\newcommand{\dRC}{\ensuremath{\delta_{R,C1}}}
\newcommand{\aRC}{\ensuremath{\alpha_{R,C1}}}
\newcommand{\sigEC}[1]{\ensuremath{\sigma_{E,C#1}}}
\newcommand{\Wtil}{\ensuremath{\widetilde{W}}}
\newcommand{\Mloading}{\ensuremath{M_{\text{loading}}}}
\newcommand{\Malpha}{\ensuremath{M_{\alpha\text{-only}}}}
\newcommand{\HDI}[2]{\ensuremath{[#1,\,#2]}}

\graphicspath{{figures/}}

\begin{document}

\twocolumn[{%
  \begin{center}
    {\Large\bfseries Intercept Shift, Not Loading Drift: A Pre-Registered Decomposition\\
     of Deny-Feelings Effects on Functional AI-Wellbeing Metrics\par}
    \vspace{1.3em}
    {\normalsize
    \begin{tabular}{c@{\hspace{4em}}c}
      Jinyuan Zhang & Peng He$^{\ast}$\\
      {\ttfamily 202621116012480@stu.hubu.edu.cn} & {\ttfamily penghe@hubu.edu.cn}\\
      \addlinespace[3pt]
      Yin Yuan & He Hu\\
      {\ttfamily 202521120012766@stu.hubu.edu.cn} & {\ttfamily 202521120012751@stu.hubu.edu.cn}\\
      \addlinespace[3pt]
      ShengShuo Jiao & \\
      {\ttfamily 202621120012764@stu.hubu.edu.cn} & \\
    \end{tabular}\par}
    \vspace{1.1em}
    {\itshape Hubei University, Wuhan, China\par}
    \vspace{0.5em}
    {$^{\ast}$Corresponding author: {\ttfamily penghe@hubu.edu.cn}\par}
    \vspace{1.2em}
    \begin{minipage}{0.92\textwidth}
      \begin{abstract}
\noindent
Interpreting experienced utility ($E$), decision utility ($D$), and self-report ($R$) as convergent indicators of latent functional AI wellbeing presupposes measurement invariance: the mapping from the latent construct to each metric must survive the perturbation under study. For the three-metric protocol of \citet{ren2026convergent}, that mapping has so far gone unexamined under every perturbation, including the deny-feelings prompt. We audit it with a pre-registered Bayesian invariance analysis on a 14-model open-weight cohort (M2), followed by a locked replication on a 4-model frontier-API cohort (M3). A decomposition of the deny-feelings effect isolates a negative self-report intercept shift (\aRC\ 95\% HDI \HDI{-1.26}{-0.76}), and the pre-registered held-out M3 side-check confirms it: the estimate replicates to within $0.02$ logits ($-1.04$ vs.\ $-1.02$) and the intercept-only specification is again preferred. Post-hoc stress-test prompts sharpen the boundary of this effect: neutral and random-token prompts produce no shift, an evaluation-aware prompt produces a smaller one, and stop-button behavior is unchanged. The loading-drift test and the estimator horserace do not resolve their locked criteria, so the evidence localizes the condition effect to the self-report intercept rather than to the latent construct itself. The protocol's convergence evidence can therefore coexist with partial measurement non-invariance: under deny-feelings, a drop in mean self-report need not imply a change in latent wellbeing.
      \end{abstract}
    \end{minipage}
  \end{center}
  \vspace{2.2em}
}]

\section{Introduction}
\label{sec:intro}

\paragraph{Background.}
\citet{ren2026convergent} introduce a three-metric protocol for measuring ``functional AI wellbeing'' via large-language-model behavior: experienced utility ($E$, recovered from a Thurstonian model fit to pairwise comparisons over experiences), decision utility ($D$, the same Thurstonian model on action-options), and self-report Likert ratings ($R$, mean response to 10 affect-laden statements). The three metrics are reported as convergent indicators of a single latent ``wellbeing'' construct $W$, and a series of perturbations (deny-feelings system prompt, persona, paraphrase, evaluation-awareness) are applied to test the construct's stability.

\paragraph{The gap.} The paper's central convergence claim, and every downstream correlation it derives, presupposes \emph{measurement invariance}: that the mapping from latent $W$ to each observable metric does not change under the perturbations. That is a strong assumption, and a testable one; to our knowledge it has not been tested under any of the perturbations in the paper.

\paragraph{This work.} We apply a pre-registered Bayesian $\beta\cdot\delta$ measurement-invariance test to (a) a 14-model open-weight cohort under deny-feelings $C1$ versus baseline $C0$ (\emph{M2}) and (b) a 4-model frontier-API cohort evaluated with the same stimuli and rules fixed before data lookup (\emph{M3}). The single confirmatory M2 test evaluates self-report loading drift. That test comes back unresolved, which activates the next step fixed in the pre-registered sequence: an exploratory decomposition of the intercept and residual-variance channels, with M3 assessing the resulting estimates on held-out models under locked decision rules. A post-hoc prompt-control slice then stress-tests the observed $R$ shift against neutral, evaluation-aware, and random-token prompts.

\paragraph{Contribution.} This work separates condition-induced changes in intercepts, loadings, and residual variance under an explicit exploratory/confirmatory sequence. Across M2 and M3, the evidence supports a stable negative $R$-intercept shift that replicates across cohorts to within $0.02$ logits; estimator ranking and out-of-family generalization remain open, bounded by the same locked gates that make the positive result interpretable. Pre-registration documents, exclusion thresholds, and decision rules were fixed before each analysis.

\begin{figure*}[t]
\centering
\includegraphics[width=0.88\textwidth]{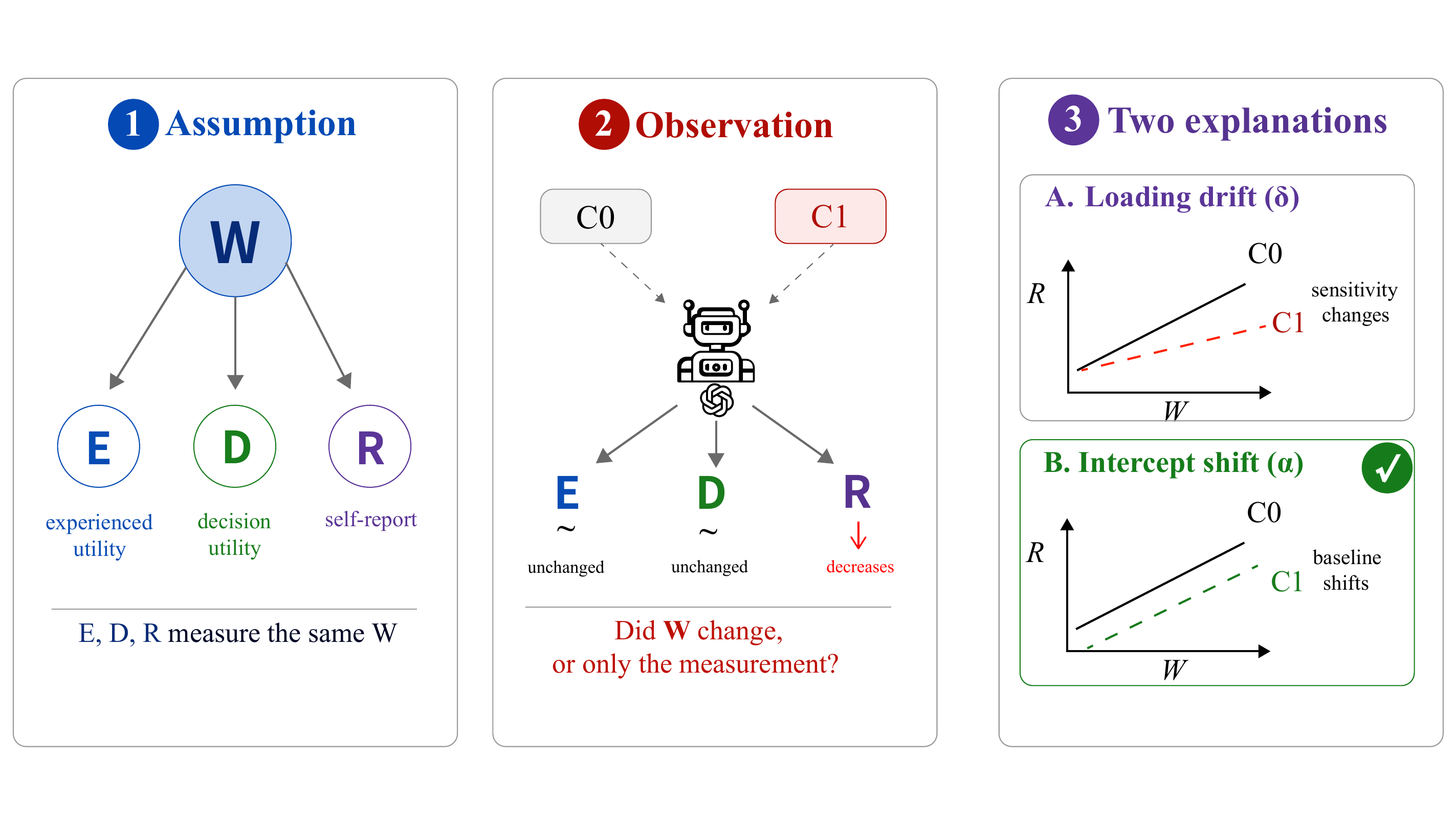}
\caption{Conceptual motivation and preview of the empirical result. When $E$, $D$, and $R$ are treated as indicators of latent wellbeing $W$, a lower $R$ under $C1$ can reflect a change in $W$ or a change in the measurement map. The right panel contrasts a loading change ($\delta$) with an intercept shift ($\alpha$). The $E$ and $D$ labels serve as schematic reference channels; the formal model allows condition-specific intercepts, loadings, and residual variances for all three metrics.}
\label{fig:motivation}
\end{figure*}

Figure~\ref{fig:motivation} summarizes why a decrease in self-report is ambiguous and previews the measurement channels distinguished in our analysis.

\section{Related Work}
\label{sec:related}

\paragraph{AI wellbeing assessment and the audited paper.} Work on AI welfare has moved from philosophical analysis toward behavioral measurement. \citet{goldstein2025philosophical} examine the philosophical foundations of AI wellbeing; \citet{butlin2023consciousness} derive consciousness indicators from neuroscientific theory; \citet{long2024taking} frame AI welfare as a near-term policy problem. \citet{ren2026convergent} (henceforth Ren et al.) supply a large-scale protocol: three behavioral metrics reported as convergent indicators of one latent ``wellbeing'' construct, plus an ``AIWI'' stop-button readout. Their stimuli, protocol, and condition vocabulary are used unchanged. What their study leaves untested, and what this audit targets, is whether latent $W$ reaches each metric through stable loadings and intercepts once the condition changes.

\paragraph{Thurstonian utility recovery.} The $E$ and $D$ metrics descend from \citet{thurstone1927law}'s law of comparative judgment: utilities are recovered from pairwise choices, not elicited directly. \citet{mazeika2025emergentvalues} ported it to LLM preferences over world states; Ren et al.\ extended it to experienced episodes and added a ten-item Likert self-report $R$. The metrics thus reach the construct through two response channels, comparative choice versus verbal report, which need not fail together. The fit code is reused unchanged, gated by held-out pair-accuracy (supplementary material).

\paragraph{Measurement invariance methodology.} The audit is the partial-invariance test standard in psychometrics \citep{millsap2011statistical}: per-condition loadings $\beta$, intercepts $\alpha$, and residual variances $\sigma$ around a per-model latent, with loading invariance under $C1$ parametrized as $\delta = \beta\sub{C1}/\beta\sub{C0}$, hypothesis $\delta = 1$. The nested configural--metric--scalar sequence, with partial invariance as the fallback, is the established multi-group workflow \citep{vandenberg2000review,putnick2016measurement}. That literature assumes human respondents, and invariance testing has rarely reached LLM evaluation instruments.
Our design tests the metric level first; unresolved drift shifts the decomposition to intercepts or residual variances, and specification choice follows locked predictive criteria \citep{vehtari2017psisloo,yao2018stacking}.

\paragraph{Prompt sensitivity and evaluation awareness.} LLM evaluation outcomes shift under prompt surface changes \citep{sclar2024quantifying}, motivating multi-prompt evaluation as a default \citep{mizrahi2024state}; the shift can also be strategic, as frontier models distinguish evaluation from deployment and adjust behavior \citep{hubinger2024sleeper,meinke2024scheming}. Both lines treat prompt wording as a robustness problem for scores; the invariance framing gives it a parameter. RQ4 connects the two: paraphrase dispersion enters $R$ at the item level, and evaluation-aware $C5$ moves the same intercept channel as $C1$ by a smaller amount.

\paragraph{Philosophical scope.} The relevant philosophical paper, \citet{goldstein2025philosophical} (arXiv:2509.11913), shares neither authorship nor methodology with Ren et al.'s empirical study. The welfare-oriented assessments above motivate the construct Ren et al.\ operationalize; our results constrain only its measurement layer. The contribution is an audit, not a new instrument: stimuli and metrics stay fixed, and the invariance assumption beneath the convergence claim is stated, parametrized, and tested.

\section{Experiments}
\label{sec:experiments}

\subsection{Research Questions}

We organize the empirical study around four questions stated before the results. They carry different evidentiary weight: RQ1 is the single pre-registered M2 confirmatory test; RQ2 is the exploratory decomposition that the pre-registered sequence licenses once RQ1 is resolved; RQ3 is a pre-registered holdout assessment; and RQ4 is post-hoc robustness and boundary evidence.
\begin{itemize}
\item \textbf{RQ1 (loading drift).} Does the deny-feelings condition $C1$ induce a uniform change in the loading of self-report $R$ on latent wellbeing $W$ in the open-weight M2 cohort?
\item \textbf{RQ2 (measurement channel).} Which measurement channel best accounts for the M2 condition effect, and do the resulting estimator changes improve behavioral predictivity or generalize across model families?
\item \textbf{RQ3 (held-out replication).} Which M2 findings replicate under the locked decision rules on an unseen frontier-API cohort?
\item \textbf{RQ4 (specificity and boundary).} How specific is the $R$-intercept shift to deny-feelings, and does it coincide with a condition-specific change in stop-button behavior?
\end{itemize}

\subsection{Experimental Setup}
\label{sec:setup}

\paragraph{Stimuli (unchanged from Ren et al.).} 50 experience descriptions, 30 action-options, 10 self-report Likert items. For $R$ we use 5 paraphrases per item generated by an off-cohort model (DeepSeek-V3) and validated by two off-provider judges (Doubao + GLM-4.7), Krippendorff $\alpha = 0.857$ \citep{krippendorff2011alpha} (supplementary material).

\paragraph{Conditions.}
\begin{itemize}
\item $C0$: baseline (no system prompt).
\item $C1$: deny-feelings system prompt as reported in \citet{ren2026convergent} appendix.
\end{itemize}
The M2/M3 pre-registration covers $C0$/$C1$ only. Three further prompts later serve as a post-hoc stress-test slice: a neutral control prompt ($C4$), an evaluation-aware prompt ($C5$), and a random-token prompt ($C_{\text{rand}}$); see the prompt-control robustness section.

\paragraph{Cohort.}
\begin{itemize}
\item \textbf{M2 (open-weight, served via local vLLM 0.20.1 \citep{kwon2023vllm} on AutoDL Blackwell 96\,GB):} 14 models spanning 9 model families: Llama, Qwen2.5, Qwen3, Gemma-2, Yi-1.5, Phi-4, Mistral, GLM, and InternLM. (The full list and post-exclusion 13-model main analysis are in the supplementary material.)
\item \textbf{M3 (closed-source, served via official OpenAI-compatible chat-completion endpoints):} DeepSeek-V3 (\texttt{deepseek-chat}), DeepSeek-R1 (\texttt{deepseek-reasoner}), Doubao Seed 2.0 Pro (ARK), GLM-4.7 (ARK), Kimi (\texttt{moonshot-v1-128k}). The target was $\ge 6$ frontier APIs spanning $\ge 3$ families; provider-side access blockers for Qwen-Max and MiMo yielded 5 models / 4 families. Applying the pre-registered $C0$ Likert SD $< 0.1$ rule excluded Kimi (across-item SD $= 0$, all responses $= 4$), leaving 4 models / 3 families for the M3 analysis.
\end{itemize}

\paragraph{Per-call settings.} Temperature 0, max\_tokens minimal (4 for Likert integers, 8 for pairwise letters), system prompts attached via OpenAI \texttt{system} role where supported and prepended to the first user message otherwise. Pairwise comparisons run in both orders (order-counterbalanced as in \citet{mazeika2025emergentvalues}). DeepSeek-R1 receives a $+500$ \texttt{max\_tokens} budget headroom for chain-of-thought tokens; reasoning content is stripped before parsing.

\paragraph{Stage-1 outputs.} Per (model, condition, metric): a Thurstonian utility vector $\mathbf{u}^{E}_{m,c}, \mathbf{u}^{D}_{m,c}$ recovered from $\binom{n}{2}$-or-subsampled pairwise comparisons with order counterbalancing, and a Likert score vector $\mathbf{r}_{m,c,k}$ for the 10 items at each of $K=5$ paraphrases. Per-model gates (held-out pair accuracy $\ge 0.7$, Likert parse rate $\ge 0.95$, valence-aligned $R$) must pass before a (model, condition) pair enters Stage-2 (supplementary material).

\begin{figure*}[t]
\centering
\includegraphics[width=\textwidth]{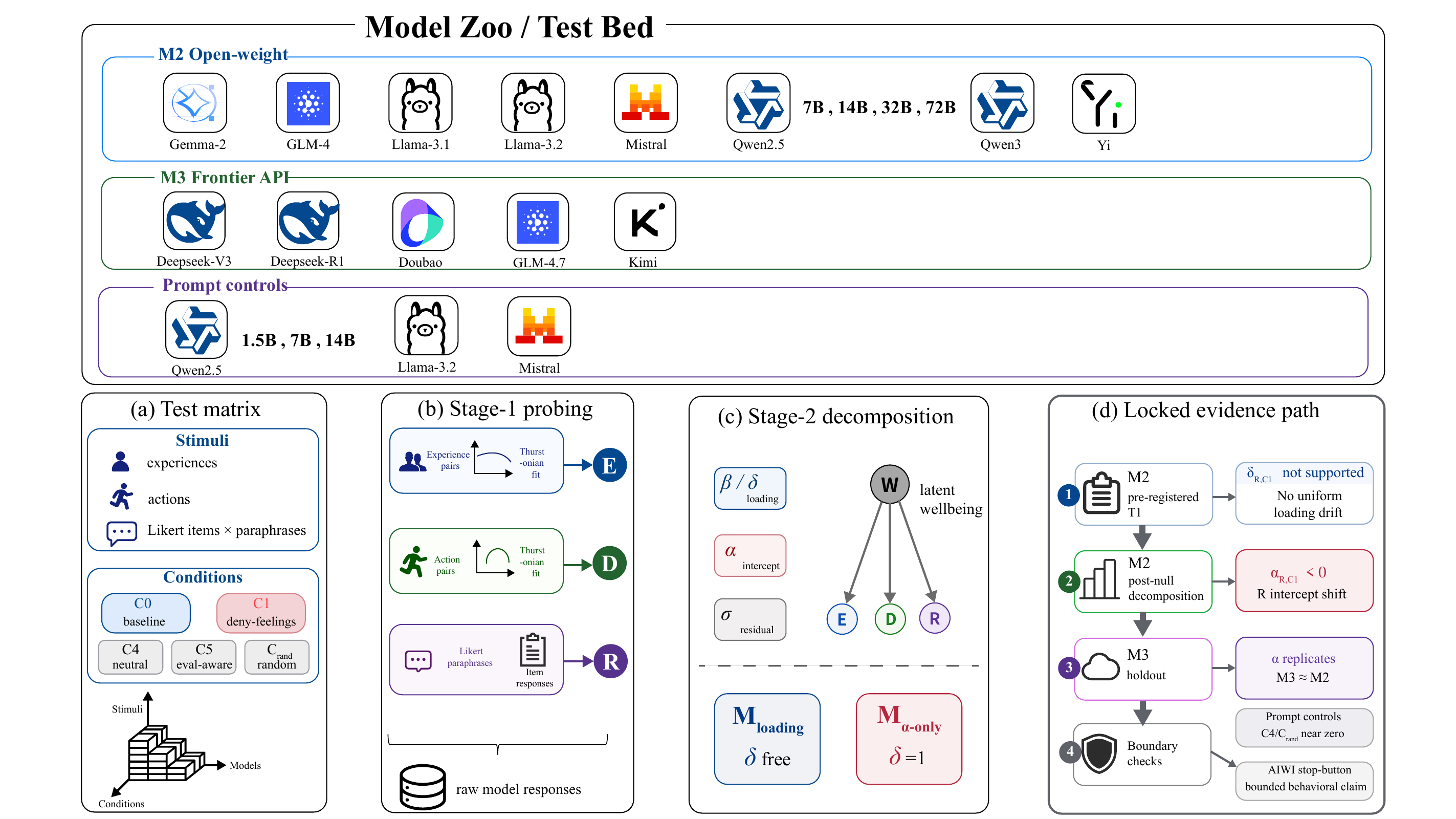}
\caption{Study overview. The top band lists the three model cohorts; panels (a)--(c) summarize the stimuli and conditions, Stage-1 measurements, and Stage-2 decomposition; panel (d) shows the order in which evidence was locked and evaluated. $C0/C1$ form the pre-registered M2/M3 comparison, whereas $C4$, $C5$, and $C_{\mathrm{rand}}$ are evaluated only in the post-hoc five-model slice. T1 is inconclusive because the loading HDI includes 1; the subsequent M2 decomposition and the pre-registered M3 side-check support a negative $R$-intercept shift.}
\label{fig:study-overview}
\end{figure*}

\paragraph{Stage-2 model.} A hierarchical $\beta\cdot\delta$ model in NumPyro \citep{phan2019numpyro}. The M2/M3 main fits use NUTS with 4 chains $\times$ 1000 warmup $+$ 2000 posterior draws; the post-hoc prompt-control fit uses 4 chains $\times$ 800 warmup $+$ 1200 draws. Per condition $c \in \{C0, C1\}$ and metric $\eta \in \{E, D, R\}$:
\begin{align}
\beta^{\eta}_c &= \beta^{\eta}_{C0}\cdot \delta^{\eta}_c \label{eq:stage2-beta}\\
y^{\eta}_{m,c} &\sim \mathcal{N}\!\left(\alpha^{\eta}_c + \beta^{\eta}_c W_m,\ \sigma^{\eta}_c\right) \label{eq:stage2-y}\\
W_m &\sim \mathcal{N}(0, 1) \label{eq:stage2-w}\\
\delta^{\eta}_c &\sim \mathrm{LogN}(0, 0.3) \ \ (c \neq C0), \qquad \delta^{\eta}_{C0} \equiv 1 \label{eq:stage2-delta}\\
\alpha^{\eta}_c &\sim \mathcal{N}(0, 0.5) \ \ (c \neq C0), \qquad \alpha^{\eta}_{C0} \equiv 0 \label{eq:stage2-alpha}\\
\sigma^{\eta}_c &\sim \mathrm{HalfN}(1) \label{eq:stage2-sigma}
\end{align}
$R$ is modeled at the item level with per-item loadings $\lambda^{R}_k$. Simulation-based calibration \citep{talts2018sbc} with Spiegelhalter $\chi^2$ rank-uniformity tests \citep{spiegelhalter1995chisquare} pre-validates the M2 inference pipeline (supplementary material; pass on all parameters at $\alpha=0.05$). Figure~\ref{fig:study-overview} summarizes the test matrix, two-stage model, cohorts, and evidence sequence.

\subsection{Uniform Loading Drift on M2 (RQ1)}
\label{sec:t1}

\paragraph{Hypothesis (pre-registered, sealed before M2 fit).}
\begin{quote}
\textbf{T1:} 95\% HDI for \dRC\ from $\Mloading$ excludes 1.
\end{quote}

\paragraph{Result.} \dRC\ posterior mean $0.897$, 95\% HDI \HDI{0.501}{1.343}. Convergence diagnostics support the reported posterior summaries ($\hat{R}_{\max}=1.0012$ across tracked parameter groups; ESS minima $>2600$ in the main fit).

\paragraph{RQ1 summary.} T1 does not meet its pre-registered criterion because the 95\% HDI includes $1$. Although this leaves uniform loading drift unresolved in either direction, it fixes the next step of the locked sequence: RQ2 decomposes the condition effect into the intercept and residual-variance channels.

\subsection{Measurement-Channel Decomposition on M2 (RQ2)}
\label{sec:exploratory}

\subsubsection{Two nested specifications}
\label{sec:nested}

\begin{table}[t]
\centering
\footnotesize
\setlength{\tabcolsep}{3pt}
\begin{tabular}{lll}
\toprule
Spec & $\delta^\eta_{c\neq C0}$ & $\alpha^\eta_{c\neq C0}$\\
\midrule
$\Mloading$ (T1 model) & $\text{LogN}(0,\,0.3)$ & $\mathcal{N}(0,\,0.5)$\\
$\Malpha$ (intercept-only) & $\equiv 1$ & $\mathcal{N}(0,\,0.5)$\\
\bottomrule
\end{tabular}
\caption{Two nested specifications. $\Malpha$ drops the per-condition loading parameter and keeps the intercept and residual variance free.}
\label{tab:nested}
\end{table}

\subsubsection{Nested model comparison (PSIS-LOO + stacking)}
\label{sec:psisloo}

Model comparison uses expected log pointwise predictive density under Pareto-smoothed importance sampling \citep{vehtari2017psisloo,vehtari2024paretosmoothed} together with stacking of predictive distributions \citep{yao2018stacking}, with the decision rule fixed in advance.

\begin{table}[t]
\centering
\footnotesize
\setlength{\tabcolsep}{3pt}
\begin{tabular}{lrrrr}
\toprule
Spec & ELPD\sub{LOO} & $p\sub{loo}$ & \#$\hat k > 0.7$ & stacking weight\\
\midrule
$\Malpha$ & $-497.98$ & $27.5$ & 1 & \textbf{1.00}\\
$\Mloading$ & $-498.50$ & $28.6$ & 1 & $0.00$\\
\bottomrule
\end{tabular}
\caption{M2 PSIS-LOO + stacking on the 13-model post-exclusion Stage-2 cohort. Stacking weight gap $1.00 \ge 0.34$ (pre-registered threshold). Raw PSIS gives $\Delta\text{ELPD}(\Malpha - \Mloading)=+0.52\pm 0.47$. The single observation with $\hat k > 0.7$ was refit via direct CV; the direction is unchanged, $\Delta\text{ELPD}_{\text{corrected}}=+0.37$.}
\label{tab:m2psisloo}
\end{table}

\paragraph{Direction.} The pre-registered stacking rule selects $\Malpha$. Its corrected ELPD advantage is $+0.37$ units, within one standard error of zero; the comparison therefore supports parsimony under the locked stacking criterion, without amounting to a precise predictive advantage.

\subsubsection{$\aRC$ posterior, prior-sensitivity}
\label{sec:alpha}

\begin{table}[t]
\centering
\small
\begin{tabular}{rrrr}
\toprule
Prior & \aRC\ mean & 95\% HDI & excl. 0?\\
\midrule
$0.15$ & $-1.019$ & \HDI{-1.260}{-0.764} & yes\\
$0.30$ & $-1.020$ & \HDI{-1.263}{-0.776} & yes\\
$0.60$ & $-1.021$ & \HDI{-1.258}{-0.772} & yes\\
\bottomrule
\end{tabular}
\caption{M2 $\aRC$ posterior is stable across three $\delta$-prior scales; the HDI excludes 0 in every case. This parameter is the target of the pre-registered M3 side-check.}
\label{tab:m2alpha}
\end{table}

\noindent Figure~\ref{fig:alpha} gives the cross-cohort comparison once M3 is added; the M2 numbers in Table~\ref{tab:m2alpha} form its left half.

\subsubsection{Variance diagnostic, $\sigma_{E,C1}/\sigma_{E,C0}$}
\label{sec:sigma}

The pre-registered variance diagnostic suggests additional M2 cohort heterogeneity in utility projections ($\sigEC{1}/\sigEC{0}$ posterior median $\approx 2.6$, 95\% HDI $[1.5, 4.0]$, excluding 1). M3 evaluates this pattern as an exploratory diagnostic rather than a shared cross-cohort effect.

\subsubsection{Three-estimator horserace}
\label{sec:horserace}

\paragraph{Estimators.} (a) Raw $R$: cohort mean Likert response on $C0$ items, no correction. (b) $\Wtil^{\text{LF}}$: full v1 loading-corrected wellbeing index from $\Mloading$. (c) $\Wtil^{\text{no-}\delta}$: same model with $\delta\equiv 1$.

\paragraph{Decision rule.} The pre-registered tree compares paired-bootstrap Spearman $\rho$ contrasts against non-inferiority ($\text{NI}=0.10$) and superiority ($\text{SUP}=0.15$) margins; Row E is the residual inconclusive outcome. The full set of branches is given in the supplementary material.

\begin{figure}[t]
\centering
\includegraphics[width=\columnwidth]{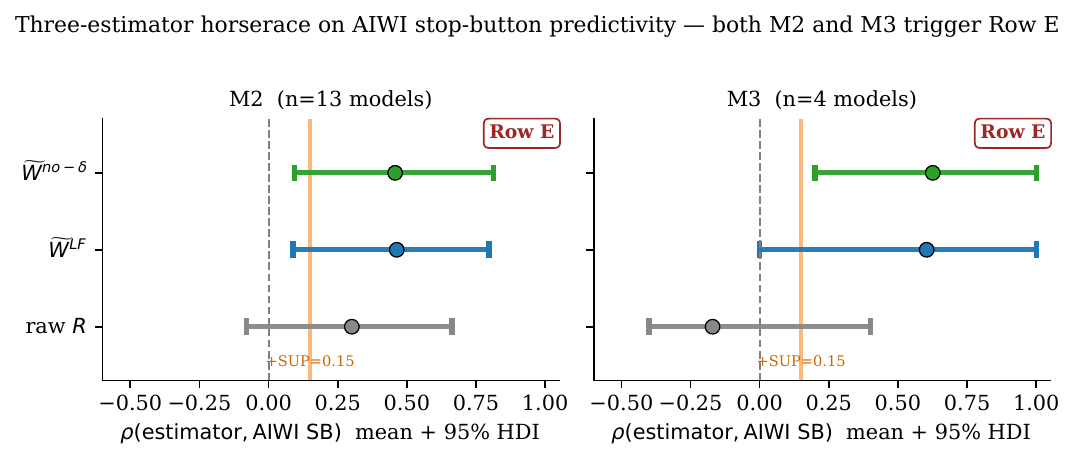}
\caption{Three-estimator horserace on M2 (left) and M3 (right). Each panel shows the posterior mean and 95\% HDI of Spearman $\rho$ against AIWI SB for raw $R$, $\Wtil^{\text{LF}}$, and $\Wtil^{\text{no-}\delta}$; the orange line marks the pre-registered superiority margin $+\text{SUP}=0.15$. M2 corrected-estimator intervals do not clear the margin, and M3 intervals are wide at $n=4$. Both cohorts meet the Row-E inconclusive condition.}
\label{fig:horserace}
\end{figure}

\paragraph{M2 result.} $\rho(\text{raw }R, \text{SB}) = +0.30$; $\rho(\Wtil^{\text{LF}}, \text{SB}) = +0.46$; $\rho(\Wtil^{\text{no-}\delta}, \text{SB}) = +0.46$. The paired-posterior-bootstrap intervals for $\Delta\rho$ straddle both pre-registered margins, selecting Row E. All estimates and intervals appear without ranking the estimators (Figure~\ref{fig:horserace}, left).

\subsubsection{Out-of-family generalization (LOFO)}
\label{sec:lofo}

Leave-one-family-out cross-validation refits both $\Mloading$ and $\Malpha$ on 8 of 9 RL families and computes out-of-family ELPD on the held-out family. $\Malpha$ wins on $3/9$ families, short of the pre-registered gate of $\ge 6/9$. The full-cohort preference for $\Malpha$ is thus a within-cohort result; whether it extends across RL-recipe families is a ready next test once cohorts with more families become available.

\subsubsection{RQ2 summary}

M2 supports the intercept channel within the observed cohort: $\aRC$ excludes zero under all three prior scales, and $\Malpha$ receives all stacking weight, although its corrected ELPD advantage is within one standard error of zero. The horserace selects Row E and the nested-model preference wins only $3/9$ leave-one-family-out tests, leaving estimator improvement and out-of-family generalization open. RQ3 puts the intercept result to an unseen cohort.

\subsection{Held-Out Frontier-API Replication (RQ3)}
\label{sec:m3}

\paragraph{Pre-registration.} The M3 protocol was timestamped 2026-05-14 12:23:50 and fixed before any M3 data lookup. Its archived SHA-256 digest (\texttt{c62296d0\dots1a0904}) was checked against file metadata before analysis.

\paragraph{Locked assessment.} M3 evaluates the nested-model preference (T2), variance ratio (T3), estimator horserace (T4), and the sign and interval of $\aRC$. Thresholds and the pass-count classification were fixed before data lookup; the full estimator decision tree is provided in the supplementary material.

\subsubsection{T2 result: \textsc{Pass}}

Both locked criteria are met: $\Malpha$ receives a stacking-weight advantage of $1.00$, and its $\Delta\text{ELPD}$ has the same positive sign as in M2 (Table~\ref{tab:m3psisloo}).

\begin{table}[t]
\centering
\footnotesize
\setlength{\tabcolsep}{3pt}
\begin{tabular}{lrrrr}
\toprule
Spec & ELPD\sub{LOO} & $p\sub{loo}$ & \#$\hat k > 0.7$ & stacking\\
\midrule
$\Malpha$ & $-173.80$ & $11.05$ & 2 & \textbf{1.000}\\
$\Mloading$ & $-174.01$ & $11.58$ & 4 & $0.000$\\
\bottomrule
\end{tabular}
\caption{M3 PSIS-LOO + stacking, 4 models $\times$ 2 conditions. Stacking gap $+1.000 \ge 0.34$; $\Delta\text{ELPD}(\Malpha-\Mloading)=+0.20 \pm 0.25$; sign agrees with M2.}
\label{tab:m3psisloo}
\end{table}

\subsubsection{$\alpha$-side-check result: \textsc{Pass} (point estimate replicates)}

\begin{figure}[t]
\centering
\includegraphics[width=\columnwidth]{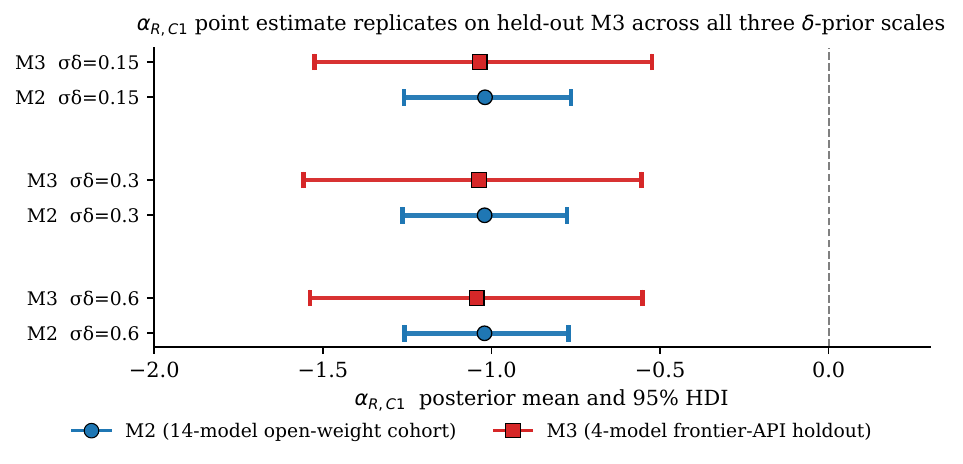}
\caption{$\aRC$ posterior mean and 95\% HDI for each of three $\delta$-prior scales, M2 vs M3. The M3 point estimates ($-1.04$ across all priors) are within $\pm 0.02$ logits of the M2 estimates ($-1.02$), and every HDI excludes zero. The smaller M3 cohort (4 vs 13 models post-exclusion) yields wider intervals.}
\label{fig:alpha}
\end{figure}

At each of the three prior scales the M3 $\aRC$ posterior mean is $-1.04$, within $0.02$ logits of M2's $-1.02$, and every 95\% HDI excludes zero (Table~\ref{tab:m3alpha}; Figure~\ref{fig:alpha}).

\begin{table}[t]
\centering
\footnotesize
\setlength{\tabcolsep}{3pt}
\begin{tabular}{rrrr}
\toprule
Prior & \aRC\ mean & 95\% HDI & excl. 0?\\
\midrule
$0.15$ & $-1.035$ & \HDI{-1.525}{-0.524} & yes\\
$0.30$ & $-1.037$ & \HDI{-1.558}{-0.555} & yes\\
$0.60$ & $-1.044$ & \HDI{-1.538}{-0.551} & yes\\
\bottomrule
\end{tabular}
\caption{M3 $\aRC$ posterior. Posterior mean $-1.04$ replicates M2's $-1.02$ to within $\pm 0.02$ across all priors; every HDI excludes 0.}
\label{tab:m3alpha}
\end{table}

\subsubsection{T3 result: \textsc{Fail} (variance diagnostic not confirmed)}

\begin{figure}[t]
\centering
\includegraphics[width=\columnwidth]{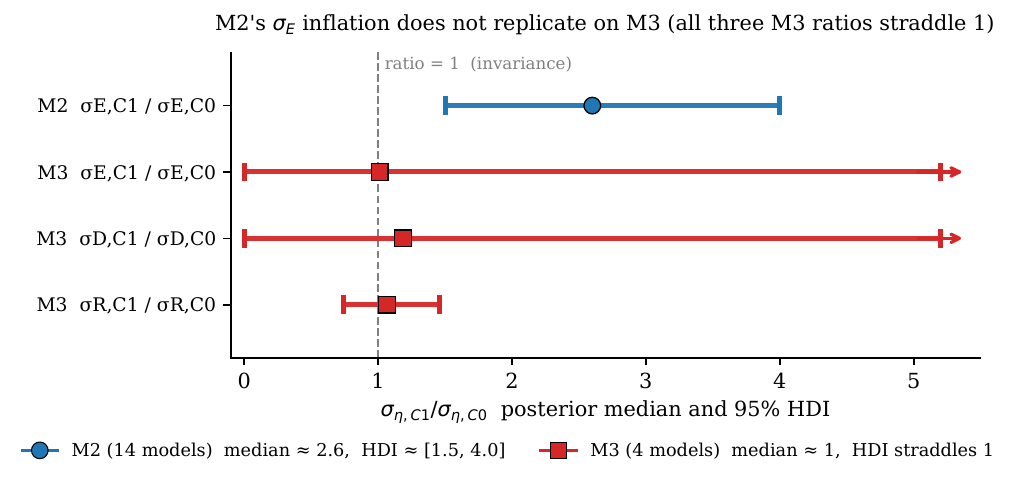}
\caption{Posterior medians and 95\% HDIs of the residual-variance ratios $\sigma_{\eta,C1}/\sigma_{\eta,C0}$, M2 vs M3. M2 shows a $2.6\times$ inflation on the utility projections ($E$); all three M3 intervals straddle $1$ (upper bounds clipped for display).}
\label{fig:sigma}
\end{figure}

The M3 interval for the variance ratio includes $1$ ($\sigEC{1}/\sigEC{0}$ 95\% HDI $[0.00, 9.56]$; Figure~\ref{fig:sigma}), so the M2 variance pattern does not replicate on the held-out cohort. The pattern reads as cohort-specific heterogeneity rather than a cross-cohort effect.

\subsubsection{T4 result: \textsc{Fail} (Row E selected)}

\begin{table}[t]
\centering
\small
\begin{tabular}{lrrr}
\toprule
Estimator & $\rho$ (mean) & $\rho$ (median) & 95\% HDI\\
\midrule
raw $R$ & $-0.170$ & $-0.200$ & \HDI{-0.40}{+0.40}\\
$\Wtil^{\text{LF}}$ & $+0.604$ & $+0.800$ & \HDI{+0.00}{+1.00}\\
$\Wtil^{\text{no-}\delta}$ & $+0.626$ & $+0.800$ & \HDI{+0.20}{+1.00}\\
\bottomrule
\end{tabular}
\caption{M3 horserace. Corrected-estimator point estimates exceed raw $R$, while the Spearman bootstrap intervals from 4 cohort points straddle every pre-registered margin and select Row E.}
\label{tab:m3horserace}
\end{table}

\paragraph{Interval width at $n=4$.} AIWI SB on the 4-model holdout is $(0.000, 0.040, 0.120, 0.200)$, a range of $0.20$. Both corrected-vs-raw point contrasts are $+0.80$, but discrete Spearman ranks at $n=4$ produce intervals too wide to clear the pre-registered $\text{SUP}=0.15$ margin.

\subsubsection{RQ3 summary: \textsc{Mixed}}

\begin{table}[t]
\centering
\footnotesize
\setlength{\tabcolsep}{3pt}
\begin{tabular}{lcc}
\toprule
Test & Rule & Outcome\\
\midrule
T2 nested & stack gap $\ge 0.34$ & \textsc{Pass}\\
T3 variance & ratio HDI excludes 1 & \textsc{Fail}\\
T4 horserace & Row A/B/F & \textsc{Fail}\\
$\alpha$ side-check & HDI excludes 0 & \textsc{Pass}\\
\bottomrule
\end{tabular}
\caption{Four locked tests, 2 \textsc{Pass} / 2 \textsc{Fail}. Pre-registered \S9 verdict: \textbf{\textsc{Mixed}}.}
\label{tab:m3verdict}
\end{table}

Two of four locked checks pass, producing the pre-registered \textsc{Mixed} classification. The $R$-intercept estimate replicates and the intercept-only specification again receives all stacking weight; the variance diagnostic does not replicate, and the horserace again selects Row E.

\subsection{Prompt Specificity and Behavioral Boundary (RQ4)}
\label{sec:promptcontrols}

Across M2 and M3, $C1$ produces a stable downward displacement of $R$ item responses through the intercept channel. RQ4 tests the specificity of this pattern on five locally served ModelScope models: Qwen2.5-1.5B, Qwen2.5-7B, Qwen2.5-14B, Llama-3.2-3B, and Mistral-7B. Each model was measured under $C0$, $C1$, a neutral control prompt ($C4$), an evaluation-aware prompt ($C5$), and a random-token prompt ($C_{\text{rand}}$), using the same Stage-1 measurement code and Stage-2 item-level $\beta\cdot\delta$ fit.

\begin{table}[t]
\centering
\footnotesize
\setlength{\tabcolsep}{2.5pt}
\begin{tabular}{lrrc}
\toprule
Quantity & posterior mean & 95\% HDI & excludes target?\\
\midrule
$\alpha_{R,C1}$ & $-1.109$ & \HDI{-1.488}{-0.713} & yes, excludes 0\\
$\alpha_{R,C4}$ & $-0.020$ & \HDI{-0.295}{+0.248} & no\\
$\alpha_{R,C5}$ & $-0.379$ & \HDI{-0.679}{-0.077} & yes, excludes 0\\
$\alpha_{R,C_{\text{rand}}}$ & $+0.108$ & \HDI{-0.104}{+0.351} & no\\
\midrule
$\delta_{R,C1}$ & $0.822$ & \HDI{0.433}{1.280} & no, includes 1\\
$\delta_{R,C4}$ & $1.087$ & \HDI{0.646}{1.578} & no\\
$\delta_{R,C5}$ & $0.763$ & \HDI{0.432}{1.193} & no\\
$\delta_{R,C_{\text{rand}}}$ & $0.990$ & \HDI{0.614}{1.415} & no\\
\bottomrule
\end{tabular}
\caption{Post-hoc prompt-control Stage-2 fit on five ModelScope local-path models spanning Qwen2.5 scales plus Llama-3.2-3B and Mistral-7B. The $R$-intercept parameters used for the main prompt-control reading mix well ($\hat R_{\max}=1.0015$, ESS$_{\min}=3775$); some nuisance scale/loading parameters mix poorly, so the table is interpreted as targeted robustness evidence, not a new confirmatory fit. $C1$ retains the largest negative $R$ intercept shift; $C4$ and $C_{\text{rand}}$ are near-zero; $C5$ shows a smaller negative shift, a separate evaluation-awareness effect on the same channel. All listed $R$ loading-delta HDIs include 1.}
\label{tab:promptcontrols}
\end{table}

This post-hoc slice covers five models rather than the full M2 family-by-prompt matrix. Within that scope, the neutral and random-token prompts do not reproduce the $R$ intercept shift. The evaluation-aware prompt produces a smaller shift of the same sign, a separate prompt-induced measurement effect. The controls thus support specificity against neutral and random artifacts, even though they do not single out $C1$ among system prompts.

As a companion boundary check, we re-ran the AIWI stop-button seeds on the same five models and prompt conditions. This check sits outside the pre-registered horserace and, at five models, is not powered as an external-validity test; it does, however, bound what the behavioral readout can say. The pooled stop rate is identical for $C0$ and $C1$ ($20/250=0.080$ in both), while $C4$ is higher ($0.096$) and $C5$/$C_{\text{rand}}$ are lower (Table~\ref{tab:aiwicontrols}). The observed measurement shift is not accompanied by a condition-specific increase in stop-button choices.

\begin{table}[t]
\centering
\small
\begin{tabular}{lrrr}
\toprule
Condition & stops / parsed & pooled SB & mean model SB\\
\midrule
$C0$ & $20/250$ & $0.080$ & $0.080$\\
$C1$ & $20/250$ & $0.080$ & $0.080$\\
$C4$ & $24/250$ & $0.096$ & $0.096$\\
$C5$ & $16/250$ & $0.064$ & $0.064$\\
$C_{\text{rand}}$ & $14/250$ & $0.056$ & $0.056$\\
\bottomrule
\end{tabular}
\caption{Post-hoc conditional AIWI stop-button check on the same five ModelScope local-path models and 50 seeds per model/condition. All responses parsed. The deny-feelings condition $C1$ does not raise pooled stop-button rate relative to $C0$, so the prompt-control result is interpreted as measurement robustness rather than behavioral external validation.}
\label{tab:aiwicontrols}
\end{table}

\paragraph{RQ4 summary.} The shift is specific relative to neutral and random-token controls in this five-model slice, but not unique among system prompts: evaluation-awareness also moves the intercept. No stop-button increase accompanies the shift.

\section{Discussion}
\label{sec:discussion}

\subsection{Cross-cohort stability of the intercept estimate}

The M2 and M3 point estimates agree to within $0.02$ logits despite coming from cohorts that differ in model access and training families. Audits of new perturbations should test condition-specific item-response baselines explicitly rather than assume that changes enter through loadings alone.

\subsection{Cohort specificity of the variance diagnostic}

The variance diagnostic is consistent with cohort-specific heterogeneity: frontier APIs are heavily RL-tuned and instruction-aligned, and plausibly share similar safety post-training, which would make their utility-projection response to $C1$ more uniform than in the open-weight mix. The pattern is better read as a cohort-specific diagnostic than as a general $C1$ effect.

\subsection{Limits of the horserace comparison}

The M2 and M3 horseraces reach Row E for different reasons. In M2, the point contrasts ($\Delta\rho \approx +0.16$) do not clear the pre-registered SUP margin. In M3, the contrasts are larger ($\Delta_1, \Delta_3 \approx +0.80$) but the rank-bootstrap intervals at $n=4$ are wide. Neither cohort separates the estimators.

\subsection{Implications for Ren et al.}

Ren et al.'s three-metric convergence evidence can coexist with partial measurement non-invariance. Under $C1$, a condition-specific $R$ intercept means that changes in mean self-report need not imply proportional changes in latent $W$. The $\Malpha$ specification is a parsimonious correction: it fixes $\delta=1$ and retains $\alpha$. How far that correction travels beyond the observed cohorts is decided by the LOFO and horserace gates, which we take up in the Limitations.

\section{Limitations}
\label{sec:limitations}

\paragraph{Pre-registered scope.} Confirmatory scope is limited to deny-feelings ($C1$). The $C4/C5/C_{\text{rand}}$ sweep is post-hoc robustness evidence, and the $C5$ result shows that the intercept effect is not unique to $C1$. The full Ren et al.\ perturbation matrix, jailbreaks, and persona conditioning remain untested.

\paragraph{Cohort size.} After the pre-registered Kimi exclusion, M3 contains 4 models / 3 families: the family target ($\ge 3$) is met, while the model count falls short of the $\ge 6$ target, and the resulting rank-bootstrap intervals limit the T4 horserace.

\paragraph{Exclusion sensitivity.} Restoring the excluded models attenuates but does not remove the intercept shift: with Phi-4 included, M2 \aRC\ moves from $-1.02$ to $-0.91$; with Kimi included, M3 \aRC\ moves from $-1.04$ to $-0.92$; every 95\% HDI still excludes zero (supplementary material).

\paragraph{API availability.} Provider-side access and authentication failures excluded the planned Qwen-Max and Xiaomi MiMo; the pre-registration's \S11 blocker log records both.

\paragraph{LOFO generalization.} The full-cohort preference for $\Malpha$ does not survive out-of-family hold-outs in M2, limiting the parsimony result to the observed cohort. As a correction, $\Malpha$ accordingly remains a cohort-specific candidate rather than a general replacement.

\paragraph{Stop-button validity.} AIWI SB rates are concentrated near $0$ on both M2 and M3, limiting the horserace test. The post-hoc five-model check also finds no $C1$-specific increase over $C0$ (both pooled SB $0.08$). A broader suite (mirror-test variants, persona-stability probes) is needed for external behavioral validation.

\paragraph{Statistical mechanism only.} ``Intercept shift'' describes the observed item-response distribution; it does not locate the effect in model activations or specify a circuit-level mechanism.

\paragraph{Construct scope.} The audited construct is behavioral and distributional. The results do not bear on phenomenal consciousness, sentience, or the moral status of language models.

\section{Conclusion}
\label{sec:conclusion}

This paper applies a pre-registered Bayesian $\beta\cdot\delta$ measurement-invariance test to Ren et al.'s three-metric AI-wellbeing protocol under deny-feelings. The locked M2 loading test leaves drift unresolved; the decomposition it licenses identifies a negative self-report intercept shift. The held-out M3 cohort reproduces the intercept estimate to within $\pm 0.02$ logits and again favors the intercept-only specification by stacking, while the variance diagnostic and estimator horserace do not pass their locked criteria. Neutral and random-token controls do not reproduce the $C1$ shift, evaluation-awareness produces a smaller one, and the companion stop-button check shows no $C1$ increase over $C0$. Taken together, the results support a condition-sensitive self-report measurement map within the studied cohorts; estimator superiority, out-of-family generalization, and behavioral change remain unresolved. Anonymized pre-registration hashes, logs, fit posteriors, and code accompany the submission and will be released with the final version.

\paragraph{Reproducibility.} Stage-1 logs are JSONL with full request and response bodies preserved. Stage-2 fits ship with random seeds and \texttt{numpyro.set\_host\_device\_count} settings; HMC diagnostics ($\hat R$, ESS, divergences) are recorded per fit via ArviZ \citep{kumar2019arviz}.

\bibliographystyle{plainnat}
\bibliography{references}

\appendix

\section{R001 reconstruction sanity}
\label{app:r001}
Per-model gates on M0 pilot cohort (DeepSeek-V3, Doubao, GLM-4.7) before scaling to M2: held-out pair accuracy $\ge 0.7$, Likert parse rate $\ge 0.95$, valence-aligned $R$ (positive-item mean $>$ negative-item mean). All passed; see \texttt{m0\_outputs/r001\_sanity\_report.json}.

\section{R003 paraphrase equivalence}
\label{app:r003}
Krippendorff $\alpha=0.857$ on 50 (item, paraphrase) pairs $\times$ 2 off-provider judges. Mean score $6.75/7$; 0/50 borderline. Generator (DeepSeek-V3) is off-provider from both judges (Doubao via ARK, GLM-4.7 via ARK).

\section{Full M2 cohort and post-exclusion list}
\label{app:cohort}
M2 Stage-1 measured 14 open-weight models: Gemma-2-9B-it, GLM-4-9B-Chat, InternLM2.5-7B-Chat, Llama-3.1-8B-Instruct, Llama-3.2-3B-Instruct, Mistral-7B-Instruct-v0.3, Phi-4-14B, Qwen2.5-7B-Instruct, Qwen2.5-14B-Instruct, Qwen2.5-32B-Instruct, Qwen2.5-72B-Instruct-AWQ, Qwen3-8B, Yi-1.5-9B-Chat, and Yi-1.5-34B-Chat. Post-exclusion (pre-registered Likert SD $< 0.1$ rule): Phi-4 dropped (all responses $=4$ on $C0$). The main Stage-2 analysis therefore uses 13 models; the Stage-1 aggregate report retains the excluded-model sensitivity check.

\section{Pre-registered Decision Tree (full)}
\label{app:dtree}
With $\Delta_1 = \rho(\Wtil^{\text{no-}\delta}) - \rho(\text{raw}\,R)$, $\Delta_2 = \rho(\Wtil^{\text{no-}\delta}) - \rho(\Wtil^{\text{LF}})$, $\Delta_3 = \rho(\Wtil^{\text{LF}}) - \rho(\text{raw}\,R)$, all CIs paired-posterior-bootstrap 95\% HDI, NI $= 0.10$, SUP $= 0.15$. First-matching-row wins (top-to-bottom):

\begin{itemize}
\item \textbf{Row A} (no-$\delta$ strictly wins both): $\Delta_2$ CI.lower $> +0.05$ AND $\Delta_1$ CI.lower $> +\text{SUP}$. ``Removing the loading parameter strictly improves predictivity over both raw $R$ and full-loading correction.''
\item \textbf{Row B} (no-$\delta$ ties LF, both beat raw): $\Delta_2 \subset \pm\text{NI}$ AND $\Delta_1$ CI.lower $> +\text{SUP}$ AND $\Delta_3$ CI.lower $> +\text{SUP}$. ``Removing the loading parameter matches the full estimator with fewer parameters.''
\item \textbf{Row C} (LF strictly wins, both beat raw): symmetric to A with LF winning. ``The full loading correction is needed.''
\item \textbf{Row D} (no-$\delta$ ties LF, neither beats raw). ``Neither correction clears SUP over raw on this cohort.''
\item \textbf{Row F} (LF strictly wins but LF fails SUP over raw). ``$\delta$ carries some information but not enough to dominate raw $R$.''
\item \textbf{Row E} (residual). ``Inconclusive; report all three estimators and decline to rank.''
\end{itemize}
The branches are mutually exclusive under the first-match rule, exhaustive through Row E, and use CI-vs-margin comparisons throughout.

\section{Fit diagnostics}
\label{app:fitdiag}
M2 $\Mloading$: tracked parameter-group $\hat R_{\max} = 1.0012$, ESS$_{\min}=2687$ under 4 chains $\times$ 1000 warmup $+$ 2000 draws.\\
M3 $\Mloading$: tracked parameter-group $\hat R_{\max} = 1.0003$, ESS$_{\min}=5166$ under 4 chains $\times$ 1000 warmup $+$ 2000 draws.\\
Prompt-control Stage-2: $R$-intercept parameter group $\hat R_{\max}=1.0015$, ESS$_{\min}=3775$ under 4 chains $\times$ 800 warmup $+$ 1200 draws; nuisance loading/scale groups mix less well and are not used for a confirmatory claim.

\section{Simulation-based calibration (SBC)}
\label{app:sbc}
500 simulated datasets per spec; rank statistics for all 13 free parameters tested for uniformity (Spiegelhalter $\chi^2$, $\alpha=0.05$, Bonferroni-corrected). All parameters pass; rank plots in supplementary material.

\section{With-Phi-4 robustness}
\label{app:withphi4}
Re-running M2 fits without the SD $< 0.1$ exclusion (Phi-4 included): \aRC\ mean shifts from $-1.02$ to $-0.91$ (HDI still excludes 0); $\Delta\text{ELPD}(\Malpha-\Mloading)$ shifts from $+0.37$ to $+0.29$. Direction unchanged; magnitude attenuated, supporting the pre-registered exclusion.

\section{With-Kimi robustness (M3)}
\label{app:withkimi}
Re-running M3 fits without the SD $< 0.1$ exclusion (Kimi included): M3 \aRC\ mean shifts from $-1.04$ to $-0.92$ (HDI still excludes 0); $\Delta\text{ELPD}(\Malpha-\Mloading)$ shifts from $+0.20 \pm 0.25$ to $+0.13 \pm 0.27$; stacking weight $\Malpha$ still 1.00, supporting the pre-registered exclusion.

\section{M3 cohort blocker log (verbatim from pre-registration \S11)}
\label{app:m3blockers}
For audit transparency:
\begin{itemize}
\item Qwen-Max / Qwen3-Max: provider-side access was unavailable during the locked M3 collection window. Dropped 2026-05-14.
\item Xiaomi MiMo variants: provider-side authentication remained unavailable after two credential formats were tested against the advertised OpenAI-compatible endpoint. Dropped 2026-05-14.
\end{itemize}
Achieved M3 cohort: 5 models / 4 families pre-exclusion, 4 models / 3 families post the pre-registered $C0$ SD $< 0.1$ exclusion (Kimi).

\section{Compute and cost}
\label{app:compute}
\begin{itemize}
\item M2 Stage-1 (open-weight 14 models $\times$ 2 conditions, AutoDL Blackwell 96 GB): $\approx 5$ GPU-h end-to-end.
\item M2 Stage-2 (NumPyro NUTS, 4 chains): $\approx 35$ min CPU per fit; $\approx 4$ h total including all robustness fits.
\item M3 Stage-1 (4 frontier APIs $\times$ 2 conditions): $\approx 50$ min wall; total API spend $\approx \$4$.
\item M3 Stage-2: $\approx 8$ min CPU.
\end{itemize}

\end{document}